\pdfoutput=1
\documentclass[letterpaper]{article}
\usepackage[preprint]{aaai2027}  
\usepackage[hyphens]{url}
\usepackage{graphicx}
\usepackage{natbib}
\usepackage{caption}
\usepackage{booktabs}
\usepackage{amsmath}
\usepackage{amssymb}
\title{NucEngram: Conditional $n$-gram Memory for DNA Language Models}
\author{Ke Ding\textsuperscript{\rm 1,2,3},
Brian Parker\textsuperscript{\rm 3,4,5,*},
Jiayu Wen\textsuperscript{\rm 1,2,3,*}}
\affiliations{\textsuperscript{\rm 1}John Curtin School of Medical Research, Australian National University, Canberra, Australia\\
\textsuperscript{\rm 2}The Shine-Dalgarno Centre for RNA Innovation, Australian National University, Canberra, Australia\\
\textsuperscript{\rm 3}ARC Centre of Excellence for the Mathematical Analysis of Cellular Systems, Canberra, Australia\\
\textsuperscript{\rm 4}School of Computing, Australian National University, Canberra, Australia\\
\textsuperscript{\rm 5}Biological Data Science Institute, Australian National University, Canberra, Australia\\
\textsuperscript{*}Corresponding authors: Brian.Parker@anu.edu.au, Jiayu.Wen@anu.edu.au}

\begin{document}
\maketitle

\begin{abstract}
Genomic language models add capacity by adding dense computation at every nucleotide, yet much of what they must learn, such as transcription-factor motifs, splice signals and CpG-associated patterns, consists of short sequences that recur throughout the genome and can be looked up rather than recomputed. We introduce NucEngram, to our knowledge the first bidirectional DNA encoder with conditional $n$-gram memory: overlapping $n$-grams are mapped by frozen hashes to learned lookup tables, and the retrieved rows are gated into shallow layers. We test it systematically against no-memory backbones pretrained on the same corpus, objective and length curriculum at four model sizes. The memory more than doubles the encoder's parameters while adding about $2\%$ to its arithmetic per token. With limited labelled data, fine-tuned on $0.5$--$10\%$ of the training set on most of the $18$ Nucleotide Transformer tasks, NucEngram raises mean MCC by $8$--$15\%$ over the no-memory backbone, and with half the labels it still exceeds that backbone. Under the published protocols, NucEngram performs competitively with larger models across three benchmark suites, including NT-v2 $500$M on the Nucleotide Transformer benchmark and the $2.5$B-parameter Nucleotide Transformer on GUE. Ablations show that the memory sharply reduces the model's reliance on its first backbone layer and that accuracy depends on what the tables learn in pretraining. Explicit sequence memory is thus an inexpensive way to add capacity to genomic language models.
\end{abstract}

\begin{links}
\link{Code}{https://github.com/FreakingPotato/NucEngram}
\end{links}

\section{Introduction}
Genomic language models have improved along the same axes as text models---bigger backbones, longer contexts, cheaper sequence operators---and every one of those axes buys representational capacity with dense arithmetic applied at every nucleotide. That trade fits DNA poorly. An important part of what a genomic model must know behaves like a fixed lookup: transcription-factor binding motifs, splice-site consensus sequences and CpG-associated patterns recur many times across the genome and are, to first order, position-independent maps from a short subsequence to functional meaning. Stored implicitly in dense weights, each of those patterns is re-derived by matrix multiplication every time it is read.

An explicit table serves that kind of knowledge at near-zero marginal dense arithmetic, and \emph{conditional memory}---hashing surface $n$-grams into an address so the read is a deterministic $O(1)$ gather \citep{cheng2026engram}---is the form of that idea with no index to search and no addressing to learn: capacity is added to the table, not to the computation each token goes through.

We bring conditional $n$-gram memory to a bidirectional DNA encoder and measure what it adds to genomic prediction. \textbf{NucEngram} hashes overlapping $n$-grams of several orders into fixed-size tables, reads them by lookup, and gates the result into the residual stream at two shallow layers, so the backbone can spend its dense computation on contextual composition while the table supplies recurring primitives.

Our contributions are as follows.

\begin{itemize}

\item \textbf{A systematic test of conditional memory in a DNA encoder.}
To our knowledge, this is the first systematic test of conditional $n$-gram memory in a bidirectional DNA encoder. At four model sizes we pretrain NucEngram alongside no-memory backbones on the same corpus, objective and length curriculum, and compare the two by frozen probing, by fine-tuning at five label budgets and by removing backbone layers; redrawing the tables tests what the memory stores. The only prior genomic adaptation we know of, Gengram \citep{xu2026gengram}, attaches memory to a causal mixture-of-experts decoder and evaluates a frozen backbone with zero-shot probes.

\item \textbf{Label efficiency: higher accuracy with fewer labels.}
Fine-tuned on $0.5$--$10\%$ of the training set on most of the $18$ Nucleotide Transformer tasks, NucEngram raises mean MCC by $8$--$15\%$ over the no-memory backbone, with the gain significant at every label budget. With half the labels it still exceeds that backbone, and its frozen pretrained representation is better in $11$ of $12$ size--stage pairs.

\item \textbf{Parameter efficiency: competitive with larger models.}
With $229$M parameters, NucEngram performs competitively under the published protocols with larger models on the Nucleotide Transformer benchmark, GUE and Genomic Benchmarks, including NT-v2 $500$M, which has more than twice as many parameters, and the $2.5$B-parameter Nucleotide Transformer.

\end{itemize}

\section{Background and Related Work}
\paragraph{Genomic language models.} Self-supervised pretraining is the default route from raw sequence to functional prediction, and the field has explored the same architectural axes as text. Bidirectional encoders trained with a masked objective dominate the discriminative benchmarks: DNABERT \citep{ji2021dnabert} adapted BERT \citep{devlin2019bert} to $k$-mer tokenised DNA, DNABERT-2 \citep{zhou2024dnabert2} moved to byte-pair encoding, and the Nucleotide Transformer \citep{dallatorre2025nt} scaled the recipe to billions of parameters across thousands of genomes. Autoregressive decoders instead treat the genome as a generative language, from Evo's molecular-to-genome-scale modelling \citep{nguyen2024evo} and its expansion across the domains of life \citep{brixi2026evo2} to long-context generative models such as GENERator \citep{wu2025generator}.

Orthogonal to that split is the sequence operator. Attention costs quadratic time in length, so models built for long genomic context substitute sub-quadratic alternatives: HyenaDNA \citep{nguyen2023hyenadna} replaces attention with implicit long convolutions and reaches single-nucleotide context up to a megabase, and Caduceus \citep{schiff2024caduceus} builds on selective state spaces and additionally makes the architecture reverse-complement equivariant, so a sequence and its complement are represented consistently by construction rather than by data augmentation. Sequence-to-profile models such as Enformer \citep{avsec2021enformer} use long-range sequence context to predict regulatory profiles, while SPACE extends this direction through large-scale pretraining for sequence-to-profile modelling \citep{yang2025space}. Tokenisation sets the resolution of everything downstream: single-nucleotide vocabularies preserve base-pair resolution, whereas fixed $k$-mer vocabularies blur single-nucleotide variants across overlapping tokens and byte-pair encoding makes token boundaries data-dependent. The pretraining objective also varies. NucEL uses an ELECTRA-style replaced-token discriminator instead of masked prediction \citep{ding2026nucel}. However, these approaches still increase capacity primarily through dense computation at each position and therefore retain the recomputation cost that motivates an explicit lookup table.

\paragraph{Memory-augmented language models.}
The use of lookup to replace repeated computation has evolved through several forms, each removing a different source of cost. Non-parametric retrieval augments a model with an external datastore, including nearest-neighbour interpolation over cached contexts \citep{khandelwal2020knnlm}, chunk retrieval at trillion-token scale \citep{borgeaud2022retro}, and attention over cached representations \citep{wu2022memorizing}. These methods require both a searchable index and an external corpus. Parametric memory instead makes the table part of the model. Product-key layers provide sub-linear access to large learned key--value memories \citep{lample2019productkeys} and have since been scaled within competitive language models \citep{berges2024memorylayers}. N-Grammer similarly retrieves embeddings of latent $n$-grams discretised from the input \citep{roy2022ngrammer}.

\paragraph{Conditional memory.}
\citet{cheng2026engram} further remove the addressing cost by hashing surface $n$-grams directly into memory slots. This eliminates both index search and learned addressing, reducing each read to a deterministic $O(1)$ gather. Their memory is injected into a small number of shallow layers and is reported to reduce the burden on early Transformer layers to reconstruct static local patterns. They also identify a U-shaped allocation pattern between memory and experts, together with log-linear scaling in table size. The early-layer interpretation is supported primarily by LogitLens and CKA analyses.

We adapt this module in two ways. First, tokenizer compression is unnecessary for a nucleotide alphabet and is therefore removed. Second, the module is transferred from a causal decoder with a sparse mixture-of-experts backbone to a dense bidirectional encoder trained with masked prediction.

\citet{xu2026gengram} also apply conditional memory to a genomic foundation model: Gengram retrieves the embeddings of all $k$-mers ($k\le6$) in a short causal window from directly indexed, collision-free tables and injects them at multiple backbone layers. Gengram uses a $10$B mixture-of-experts decoder and evaluates a frozen backbone with zero-shot probes, whereas we study a dense bidirectional encoder under end-to-end fine-tuning.

\section{Method}
\label{sec:method}

\paragraph{Backbone.} We use a bidirectional masked encoder---a standard modernised BERT stack \citep{warner2024modernbert} with rotary embeddings and alternating local and global attention---with a byte-level tokenizer over $\{\texttt{A},\texttt{C},\texttt{G},\texttt{T},\texttt{N}\}$ ($|V|=9$ including special tokens), trained with a masked-language objective on the GRCh38 human reference assembly \citep{navarro2021ucsc} under a length curriculum from $1024$ to $8192$ nucleotides, holding out chromosome $22$ for validation. We pretrain four sizes: \textsc{mini} ($14$M backbone parameters), \textsc{base} ($93$M), \textsc{pro} ($227$M) and \textsc{max} ($404$M). These are backbone parameters; the memory adds a further $134$M in lookup tables at every size, plus $1.5$--$3.9$M in projections that scale with width. Unless otherwise stated, downstream and mechanistic experiments use the \textsc{base} model. Backbone layers are numbered from $0$ throughout.

\begin{figure*}[t]
\centering
\includegraphics[width=\textwidth]{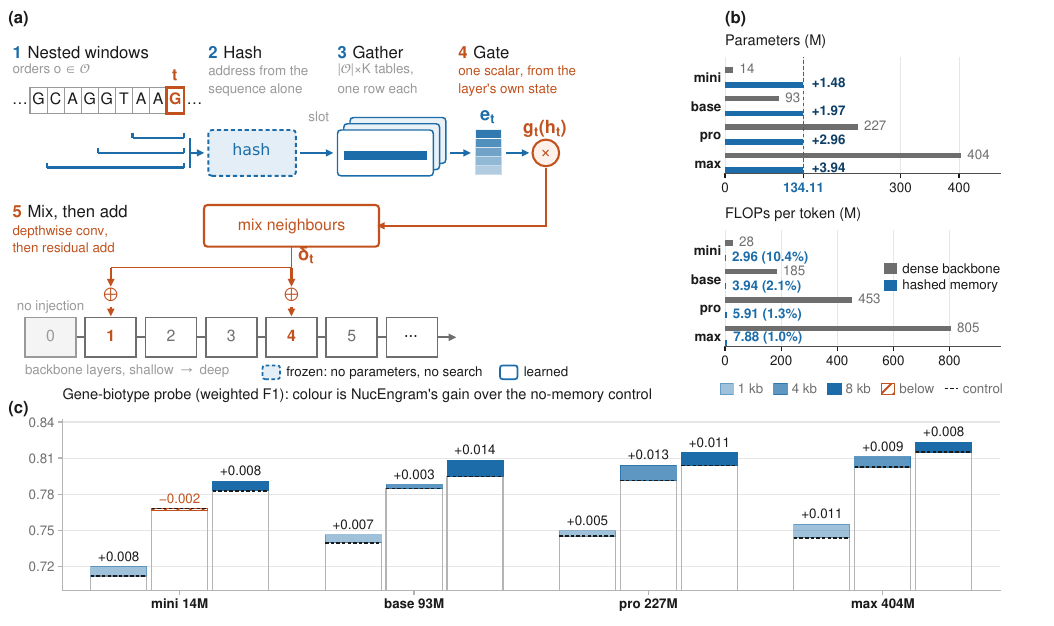}
\caption{\textbf{NucEngram architecture and scaling.}
\textbf{(a)} Frozen hashes map nested $n$-grams to lookup tables, whose outputs are gated and injected at layers $1$ and $4$.
\textbf{(b)} The tables add a constant $134.11$M parameters, while the memory's arithmetic relative to the backbone falls from $10.4\%$ at \textsc{mini} to $1.0\%$ at \textsc{max}.
\textbf{(c)} Frozen GENCODE probes across the $1$, $4$, and $8$\,kb pretraining stages: NucEngram is ahead of its no-memory control in $11$ of $12$ size--stage pairs.}
\label{fig:arch}
\end{figure*}

\paragraph{Memory.} The memory module (Figure~\ref{fig:arch}) follows Engram \citep{cheng2026engram}: multi-head multiplicative-XOR hashing into prime-sized per-order tables, a normalised dot-product gate, a short dilated depthwise convolution, and residual injection at shallow layers.

\begin{figure*}[t]
\centering
\includegraphics[width=\textwidth]{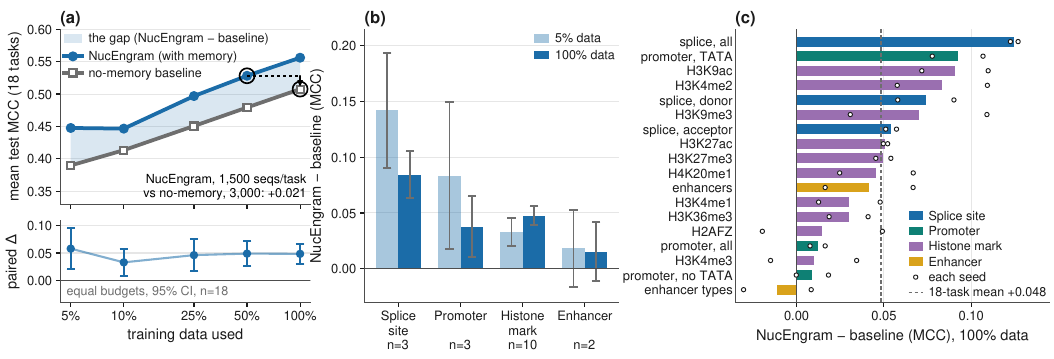}
\caption{\textbf{Higher mean MCC with half the fine-tuning labels on the 18 Nucleotide Transformer tasks.} NucEngram against the no-memory \textsc{base} backbone under the controlled protocol (Section~\ref{sec:results}). Budgets of $5$--$100\%$ are $150$ to $3{,}000$ training sequences per task from a fixed pool, $0.5$--$10\%$ of the full training set for $15$ of the $18$ tasks; Table~\ref{tab:mainntv2} instead uses the full benchmark training sets.
\textbf{(a)} Mean test MCC over the $18$ tasks at five budgets. The ringed points compare NucEngram at $1{,}500$ sequences per task with the no-memory backbone at $3{,}000$. Lower strip: paired differences at equal budgets, with $95\%$ confidence intervals over tasks.
\textbf{(b)} Mean memory gain by biological category at equal budgets of $5\%$ and $100\%$. Error bars show paired standard errors across tasks.
\textbf{(c)} Task-level gains with both arms at $100\%$. Open circles show individual seeds and the dashed line shows the mean across all $18$ tasks.}
\label{fig:benefit}
\end{figure*}

Let $x_{1:T}$ be the input token ids and $\mathcal{O}=\{3,4,5,6,8\}$ the $n$-gram orders. For order $o$ and head $k\in\{1,\dots,K\}$ ($K=4$), the length-$o$ window ending at position $t$ is hashed to a table slot by
\begin{equation}
h_{o,k}(t)\;=\;\Big(\bigoplus_{j=0}^{o-1} x_{t-j}\cdot m_{o,k,j}\Big) \bmod p_{o,k},
\label{eq:hash}
\end{equation}
where $\bigoplus$ is bitwise XOR, the multipliers $m_{o,k,j}$ are fixed random odd integers and the moduli $p_{o,k}$ are distinct primes equal to the table sizes. Both are frozen buffers, not learned, so an address is a deterministic function of the surface sequence; positions with $t<o$ are left-padded with the pad id. Each $(o,k)$ owns an embedding table $E_{o,k}\in\mathbb{R}^{p_{o,k}\times d_{\mathrm{mem}}}$ ($d_{\mathrm{mem}}=48$), and the retrieved vectors are concatenated across all orders and heads,
\begin{equation}
e_t \;=\; \big\Vert_{o\in\mathcal{O}}\big\Vert_{k=1}^{K}\; E_{o,k}\big[h_{o,k}(t)\big] \;\in\; \mathbb{R}^{|\mathcal{O}|Kd_{\mathrm{mem}}},
\label{eq:lookup}
\end{equation}
which is $\mathbb{R}^{960}$ in all our configurations. Equations~\eqref{eq:hash}--\eqref{eq:lookup} are the only place where memory capacity enters, and they contain no matrix multiplication: reading the memory is $|\mathcal{O}|K$ integer hashes and one gather, independent of table size. Because the address is a \emph{single} window ending at $t$, the retrieved vector $e_t$ is a deterministic function of the local sequence at $t$. The tables hold $4$ to $16$ slots per possible \texttt{ACGT} $n$-gram, and no \texttt{ACGT} $n$-gram shares its slot with another in all four heads (Appendix Table~\ref{tab:hash}).

The retrieved memory is admitted to the residual stream through a context-dependent gate. Writing $h^{(\ell)}_t$ for the hidden state entering injection layer $\ell$,
\begin{align}
s_t &= \frac{\big\langle \mathrm{RMSNorm}(h^{(\ell)}_t),\; \mathrm{RMSNorm}(W_k e_t)\big\rangle}{\sqrt{d}},\label{eq:score}\\
g_t &= \sigma\!\Big(\mathrm{sign}(s_t)\sqrt{|s_t|}\,/\,\tau\Big) \;\in\; (0,1),\label{eq:gate}\\
v_t &= g_t\, W_v e_t, \qquad
\delta^{(\ell)}_t = v_t + \mathrm{DWConv}(v)_t,\label{eq:delta}
\end{align}
with $W_k,W_v\in\mathbb{R}^{d\times 960}$, temperature $\tau=1$, and $\mathrm{DWConv}$ a zero-initialised depthwise convolution of kernel $4$ dilated by $\max\mathcal{O}$, which lets a position combine memory reads from neighbouring $n$-gram windows. The gate $g_t$ is a \emph{single scalar per position}: the backbone decides how much memory to admit, not which coordinates of it. The layer input becomes $\tilde h^{(\ell)}_t = h^{(\ell)}_t + \delta^{(\ell)}_t$. Memory is injected at $\mathcal{L}=\{1,4\}$, each layer owning its own tables; the module is pretrained jointly with the backbone under the same masked-language objective.

During masked-language pretraining the hasher reads the same corrupted token ids as the backbone, so the lookup cannot leak the identity of a masked nucleotide; span corruption touches $22\%$ of $3$-gram and $40\%$ of $8$-gram windows (Appendix Table~\ref{tab:hash}).

\paragraph{Capacity without arithmetic.}
At \textsc{base}, the two memory blocks add $136$M parameters to a $93$M backbone, corresponding to a $147\%$ increase. Almost all of these parameters reside in lookup tables (Figure~\ref{fig:arch}b), of which a token reads one $48$-dimensional row per order, head and injection layer, so $95$M of the $229$M parameters are active per token. The additional arithmetic comes only from $W_k$, $W_v$, and the convolution, amounting to $3.94$M FLOPs per token compared with $184.5$M for the backbone, or $2.1\%$. Because table size is set by the $n$-gram universe rather than backbone width, the tables contribute the same $134$M parameters from \textsc{mini} to \textsc{max}, while the memory's per-token FLOPs relative to the backbone fall from $10.4\%$ at \textsc{mini} to $1.0\%$ at \textsc{max} (Figure~\ref{fig:arch}b). Arithmetic counts omit the gather and the optimiser update of the tables; measured on one GPU, the memory lowers training throughput by $4.4$--$6.0\%$ and inference throughput by $4.4$--$5.2\%$, and adds $3.4$\,GiB of training and $0.5$\,GiB of inference memory at \textsc{base} (Appendix Table~\ref{tab:throughput}).

\begin{figure*}[!ht]
\centering
\includegraphics[width=\textwidth]{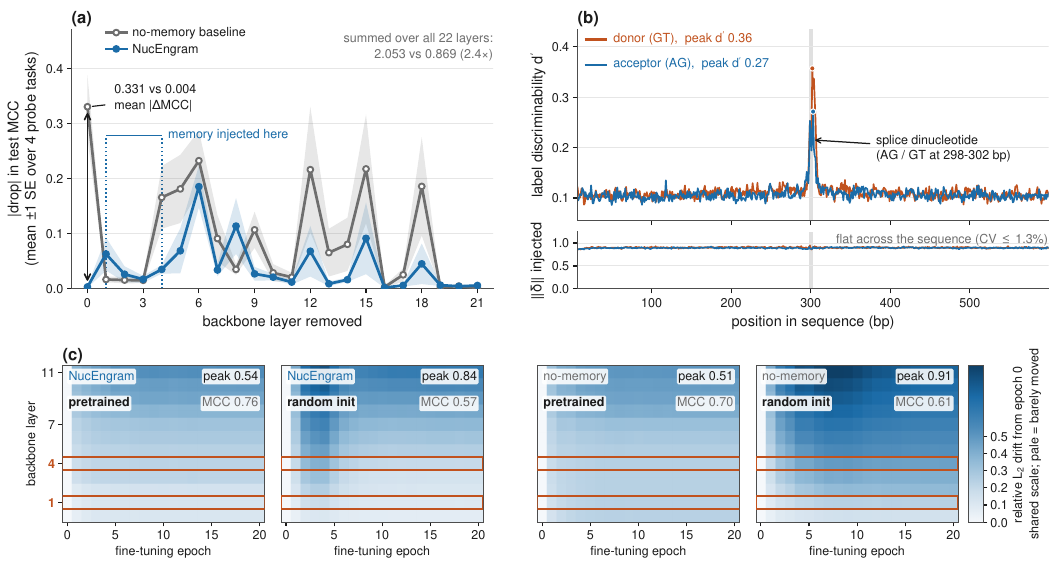}
\caption{\textbf{Layer removal, injection discriminability and fine-tuning drift at \textsc{base}.}
\textbf{(a)} Mean absolute change in test MCC over the four probe tasks when each backbone layer of the fine-tuned model is replaced by the identity.
\textbf{(b)} Discriminability $d'(t)=\lVert\mu_1(t)-\mu_0(t)\rVert/\sigma(t)$ of the layer-$1$ injection on the splice-site tasks, where $\mu_y(t)$ is its mean at position $t$ over sequences of label $y$ ($200$ per label) and $\sigma(t)$ its standard deviation at $t$ over both labels.
\textbf{(c)} Relative $L_2$ drift of each layer's representation during fine-tuning, starting from $1$\,kb-stage checkpoints or from random initialisation, averaged over the four probe tasks.}
\label{fig:mechanism}
\end{figure*}

\section{Experiments}
\label{sec:results}

We evaluate whether NucEngram improves both pretrained representations and downstream genomic prediction across GENCODE biotype classification, the Nucleotide Transformer benchmark \citep{dallatorre2025nt}, GUE \citep{zhou2024dnabert2}, and Genomic Benchmarks \citep{gresova2023genomicbench}. Full evaluation protocols and optimisation details are provided in Appendix~\ref{app:protocols}.

\paragraph{With half the labels, NucEngram exceeds the no-memory backbone.}
We compare NucEngram with a backbone that contains no memory module and
is pretrained on the same corpus with the same tokenizer, objective,
length curriculum, and architecture. The comparison covers all $18$
Nucleotide Transformer tasks at five label budgets, $150$ to $3{,}000$
training sequences per task ($5\%$ to $100\%$ of a fixed pool, and $0.5\%$ to $10\%$ of the full training set for $15$ of the $18$ tasks), under a controlled fine-tuning protocol: both arms from the $4$\,kb-stage checkpoints used for this comparison, at most $1{,}000$ test sequences per task, one learning rate, $20$ epochs and two seeds. Table~\ref{tab:mainntv2} follows the published protocol instead: full training sets, the final checkpoint, and five learning rates $\times$ three seeds selected on validation.

Fine-tuned on $1{,}500$ sequences per task, NucEngram reaches a mean test MCC of $0.528$; the no-memory backbone reaches $0.508$ with $3{,}000$ (Figure~\ref{fig:benefit}a). With each task's two seeds averaged, the paired difference is $+0.021$ ($95\%$ CI $[+0.001,+0.041]$), NucEngram is higher on $14$ of the $18$ tasks, and a two-sided Wilcoxon signed-rank test over tasks gives $p=0.024$ (Appendix Table~\ref{tab:controlled}).

At equal budgets NucEngram is ahead at all five, by $8$--$15\%$ of the no-memory mean MCC: the paired gain is $+0.058\pm0.017$ MCC ($+14.8\%$) at $150$ sequences per task and $+0.048\pm0.008$ ($+9.5\%$) at $3{,}000$ ($\pm$ is the standard error over tasks). Paired $95\%$ confidence intervals exclude zero at all five budgets, and Wilcoxon signed-rank tests give $p\leq0.008$.

The largest gains occur on tasks defined by crisp local motifs
(Figure~\ref{fig:benefit}b). At the $5\%$ budget, the mean improvement is
$+0.14$ MCC for splice-site tasks, compared with $+0.08$ for promoters,
$+0.03$ for histone marks, and $+0.02$ for enhancers.
With both arms at $3{,}000$ sequences, NucEngram improves $17$ of the $18$ tasks, with a median task-level gain of $+0.048$ MCC (Figure~\ref{fig:benefit}c).

\paragraph{Memory improves the frozen pretrained representation.}
Using a frozen-representation probe for GENCODE biotype classification, NucEngram outperforms the paired no-memory backbone in $11$ of $12$ backbone-size and curriculum-stage pairs, with a median gain of $+0.008$ weighted $F_1$ (Figure~\ref{fig:arch}c).

\begin{table*}[t]
\centering\small
\begin{tabular}{l cccccc c}
\toprule
 & HyenaDNA & DNABERT-2 & NT-v2 & NT-HumanRef & NT-v2 & NucEL & \multicolumn{1}{c}{NucEngram} \\
\cmidrule(l){8-8}
Task & \scriptsize 32\,kb ctx & \scriptsize 117M & \scriptsize 100M & \scriptsize 500M & \scriptsize 500M & \scriptsize 93M & \scriptsize 93M$^{\dagger}$ \\
\midrule
\multicolumn{8}{l}{\emph{Histone marks}} \\
\quad H2AFZ & 0.467 & 0.490 & 0.492\,\tiny{$\pm$0.012} & 0.465\,\tiny{$\pm$0.011} & 0.493 & \textbf{0.508}\,\tiny{$\pm$0.007} & 0.506\,\tiny{$\pm$0.021} \\
\quad H3K27ac & 0.421 & 0.491 & 0.487\,\tiny{$\pm$0.016} & 0.457\,\tiny{$\pm$0.010} & 0.492 & 0.470\,\tiny{$\pm$0.006} & \textbf{0.500}\,\tiny{$\pm$0.020} \\
\quad H3K27me3 & 0.550 & 0.599 & 0.595\,\tiny{$\pm$0.013} & 0.589\,\tiny{$\pm$0.009} & \textbf{0.613} & 0.611\,\tiny{$\pm$0.016} & 0.596\,\tiny{$\pm$0.013} \\
\quad H3K36me3 & 0.553 & 0.637 & 0.617\,\tiny{$\pm$0.006} & 0.594\,\tiny{$\pm$0.004} & 0.642 & 0.584\,\tiny{$\pm$0.007} & \textbf{0.651}\,\tiny{$\pm$0.002} \\
\quad H3K4me1 & 0.423 & 0.490 & 0.485\,\tiny{$\pm$0.011} & 0.468\,\tiny{$\pm$0.007} & \textbf{0.497} & 0.480\,\tiny{$\pm$0.011} & \textbf{0.497}\,\tiny{$\pm$0.015} \\
\quad H3K4me2 & 0.515 & 0.558 & 0.551\,\tiny{$\pm$0.010} & 0.527\,\tiny{$\pm$0.011} & 0.564 & 0.546\,\tiny{$\pm$0.010} & \textbf{0.589}\,\tiny{$\pm$0.015} \\
\quad H3K4me3 & 0.603 & \textbf{0.646} & 0.633\,\tiny{$\pm$0.015} & 0.622\,\tiny{$\pm$0.013} & 0.636 & 0.621\,\tiny{$\pm$0.019} & 0.624\,\tiny{$\pm$0.005} \\
\quad H3K9ac & 0.487 & \textbf{0.564} & 0.538\,\tiny{$\pm$0.015} & 0.524\,\tiny{$\pm$0.013} & 0.539 & 0.550\,\tiny{$\pm$0.011} & 0.561\,\tiny{$\pm$0.005} \\
\quad H3K9me3 & 0.419 & 0.443 & 0.445\,\tiny{$\pm$0.017} & 0.433\,\tiny{$\pm$0.009} & 0.475 & 0.474\,\tiny{$\pm$0.013} & \textbf{0.492}\,\tiny{$\pm$0.016} \\
\quad H4K20me1 & 0.590 & 0.655 & 0.648\,\tiny{$\pm$0.008} & 0.634\,\tiny{$\pm$0.013} & 0.658 & 0.640\,\tiny{$\pm$0.009} & \textbf{0.672}\,\tiny{$\pm$0.011} \\
\addlinespace[2pt]
\multicolumn{8}{l}{\emph{Enhancer}} \\
\quad Enhancer & 0.476 & 0.517 & 0.507\,\tiny{$\pm$0.009} & 0.515\,\tiny{$\pm$0.019} & 0.524 & \textbf{0.578}\,\tiny{$\pm$0.005} & 0.542\,\tiny{$\pm$0.014} \\
\quad Enhancer types & 0.445 & 0.476 & 0.465\,\tiny{$\pm$0.009} & 0.477\,\tiny{$\pm$0.014} & 0.498 & \textbf{0.536}\,\tiny{$\pm$0.002} & 0.504\,\tiny{$\pm$0.013} \\
\addlinespace[2pt]
\multicolumn{8}{l}{\emph{Promoter}} \\
\quad Promoter (all) & 0.698 & 0.754 & 0.753\,\tiny{$\pm$0.005} & 0.734\,\tiny{$\pm$0.013} & \textbf{0.778} & 0.762\,\tiny{$\pm$0.005} & 0.758\,\tiny{$\pm$0.005} \\
\quad Promoter (no TATA) & 0.729 & 0.769 & 0.766\,\tiny{$\pm$0.014} & 0.738\,\tiny{$\pm$0.008} & \textbf{0.774} & 0.769\,\tiny{$\pm$0.007} & 0.769\,\tiny{$\pm$0.010} \\
\quad Promoter (TATA) & 0.666 & 0.784 & 0.826\,\tiny{$\pm$0.019} & 0.831\,\tiny{$\pm$0.022} & 0.878 & 0.922\,\tiny{$\pm$0.004} & \textbf{0.928}\,\tiny{$\pm$0.005} \\
\addlinespace[2pt]
\multicolumn{8}{l}{\emph{Splice site}} \\
\quad Splice acceptor & 0.808 & 0.837 & 0.947\,\tiny{$\pm$0.003} & 0.941\,\tiny{$\pm$0.004} & 0.944 & 0.960\,\tiny{$\pm$0.003} & \textbf{0.966}\,\tiny{$\pm$0.002} \\
\quad Splice (all) & 0.907 & 0.855 & 0.960\,\tiny{$\pm$0.005} & 0.939\,\tiny{$\pm$0.003} & \textbf{0.967} & 0.962\,\tiny{$\pm$0.004} & 0.965\,\tiny{$\pm$0.002} \\
\quad Splice donor & 0.915 & 0.861 & 0.947\,\tiny{$\pm$0.008} & 0.952\,\tiny{$\pm$0.003} & 0.960 & \textbf{0.970}\,\tiny{$\pm$0.002} & 0.968\,\tiny{$\pm$0.002} \\
\addlinespace[2pt]
\midrule
\textbf{Mean (18 tasks)} & 0.593 & 0.635 & 0.648 & 0.636 & 0.663 & 0.664 & \textbf{0.672} \\
\bottomrule
\end{tabular}
\caption{Test MCC on the 18 Nucleotide Transformer benchmark tasks. Best results per task are shown in bold. Values for HyenaDNA, DNABERT-2, NT-v2 and NT-HumanRef are taken from Supplementary Table~7 of \citet{dallatorre2025nt}; NucEL is the published value of \citet{ding2026nucel}, a $93$M single-nucleotide encoder without memory. $\pm$ is the standard deviation over fine-tuning seeds: as published for the baselines, and over three seeds at the validation-selected learning rate for NucEngram (Appendix~\ref{app:protocols}). $^{\dagger}$Backbone parameters; the memory module ($134$M in tables, $136$M in all) brings the total to $229$M.}
\label{tab:mainntv2}
\end{table*}

\paragraph{Competitive with larger models on the Nucleotide Transformer benchmark.}
NucEngram, with a $93$M backbone, $95$M active and $229$M total parameters, reaches an unweighted mean MCC of $0.672$ on the $18$ tasks (Table~\ref{tab:mainntv2}), against $0.663$ for NT-v2 $500$M, which has more than twice as many parameters, and $0.664$ for NucEL, a $93$M single-nucleotide encoder without memory. It is ahead of NT-v2 $500$M on $12$ of the $18$ tasks.

\paragraph{Competitive on GUE and Genomic Benchmarks.}
On GUE and Genomic Benchmarks, each scored under its own convention,
NucEngram reaches an average of $75.47$ on GUE and a mean accuracy of
$0.906$ on Genomic Benchmarks, against $75.16$ and $0.899$ for NucEL and
$72.94$ on GUE for the $2.5$B-parameter multi-species Nucleotide Transformer
(Appendix Tables~\ref{tab:gue} and~\ref{tab:gb}).

\section{Analysis}
\label{sec:analysis}
\subsection{Reduced sensitivity to first-layer removal}
Removing the first backbone layer changes test MCC by $0.331$ in the no-memory model but by $0.004$ in NucEngram (mean absolute change over the four probe tasks; Figure~\ref{fig:mechanism}a). Summed over all $22$ layers, the no-memory backbone is $2.4\times$ more sensitive to layer removal. The asymmetry replicates in independently pretrained pairs at other sizes: removing layer $0$ changes MCC by $0.640$ versus $0.109$ at \textsc{mini} and $0.510$ versus $0.015$ at \textsc{pro}.

Redrawing only the two tables before fine-tuning, at their initialisation scale or at their trained scale, keeps sensitivity to removing layer $0$ low (mean absolute change $0.028$ MCC or less) but lowers the full model's MCC. With tables redrawn at the trained scale, removing layer $0$ changes MCC by $0.006$, against $0.004$ with the trained tables, while full-model MCC falls on all four probe tasks, from $0.771$ to $0.581$ on average (mean drop $0.190$, SE $0.050$; Appendix Table~\ref{tab:reinit}). Low sensitivity to first-layer removal and accurate prediction therefore separate: the first survives redrawing the tables, the second depends on their pretrained contents.

During fine-tuning, the first three NucEngram layers move about half as much as those of the no-memory backbone, with mean relative $L_2$ drift of $0.133$ versus $0.242$ (Figure~\ref{fig:mechanism}c; per task in Appendix Figure~\ref{fig:drift}). The reduction persists from random initialisation, so it is a property of the memory architecture.

\subsection{Injection discriminability peaks at splice dinucleotides}
On the splice-site tasks, the label discriminability $d'$ of the injection peaks at the canonical donor \texttt{GT} and acceptor \texttt{AG} ($0.357$ and $0.271$) and stays near $0.10$ across the surrounding $600$\,bp window (Figure~\ref{fig:mechanism}b), while the injection magnitude stays nearly constant across positions.

\subsection{Memory use concentrates on CpG-rich $n$-grams and splice sites}

The gate opens more on CpG-rich $n$-grams, and this preference lies in the gate value, not in the norm of the stored row (Appendix Figure~\ref{fig:gate_cpg}). Switching the memory off displaces the final representation $1.45\times$ more at donor splice junctions than at positions more than $40$\,bp away ($0.431$ versus $0.298$; permutation $p=2\times10^{-4}$; Appendix Figure~\ref{fig:splice_ablation}).

In a linear probe on frozen embeddings, switching the memory off costs most on splice-site tasks, reducing MCC by $0.106$, against $0.014$ on histone-mark and $0.006$ on enhancer tasks (Appendix Figure~\ref{fig:task_ablation}).

\section{Limitations and Conclusion}
NucEngram is pretrained only on the human reference genome. Extending it to multi-species and population-scale data may further improve its coverage of conserved and variable regulatory elements. The benchmark comparisons and the mechanistic analyses use \textsc{base}, except the layer-skip test, which also covers \textsc{mini} and \textsc{pro}; the frozen-representation probe covers all four sizes. Extending the downstream and mechanistic analyses across model size, memory capacity and pretraining data is the natural next step.

NucEngram adds capacity to a DNA encoder through hash-addressed lookup rather than wider dense computation: at \textsc{base}, the memory more than doubles the parameters and adds $2.1\%$ to the arithmetic per token. With limited labelled data it raises mean MCC by $8$--$15\%$ over a no-memory backbone pretrained on the same corpus, and with half the labels it still exceeds that backbone. Under the published protocols it performs competitively with larger models on the Nucleotide Transformer benchmark, GUE and Genomic Benchmarks. These results support explicit sequence memory as an inexpensive way to add capacity to genomic language models.

\section*{Acknowledgments}
We acknowledge the National Computational Infrastructure (NCI), Australia, for providing computational resources and support. This work was supported by the Australian Research Council Centre of Excellence for the Mathematical Analysis of Cellular Systems (CE230100001), the Australian National Health and Medical Research Council Ideas Grant (GNT2027770), and the Talo Scholarship and Talo Innovative Grant funded by Taiyang Zhang and Loong Wang.

\bibliography{references}

\clearpage
\appendix
\section{Code and Released Weights}
\label{app:code}
Code, pretraining configurations and the released checkpoint are available at \url{https://github.com/FreakingPotato/NucEngram}. The repository holds the model and its DeepSpeed pretraining code with the configuration of every pretraining run in this paper, the fine-tuning and probing scripts, the analysis code behind the layer-skip, table re-initialisation, drift and injection results, and the per-run records from which the benchmark tables and the controlled comparisons are computed. The released checkpoint is the \textsc{base} NucEngram encoder after the full curriculum, the model of Table~\ref{tab:mainntv2}.

\section{Implementation Details}
\label{app:impl}
\paragraph{Memory configuration.} Orders $\mathcal{O}=\{3,4,5,6,8\}$, $K=4$ heads per order, $d_{\mathrm{mem}}=48$, giving $e_t\in\mathbb{R}^{960}$. Tables are sized per order with distinct primes and total $1{,}397{,}012$ rows per injection layer; each injection layer owns its own tables. The depthwise convolution has kernel $4$ and dilation $\max\mathcal{O}=8$ is causal, and is zero-initialised, so the convolution branch starts at zero. The injection is implemented as a forward pre-hook, so backbone parameter names are unchanged and the same checkpoint loads with or without the module. Injection layers are $\mathcal{L}=\{1,4\}$, numbered from $0$.

\paragraph{Backbone sizes.} \textsc{mini} $384\times8$, \textsc{base} $512\times22$, \textsc{pro} $768\times24$, \textsc{max} $1024\times24$ (hidden $\times$ layers), with measured backbone parameter counts of $14.3$M, $92.6$M, $227.1$M and $403.8$M respectively.

\section{Fine-Tuning Protocols}
\label{app:protocols}
\paragraph{Benchmark protocol.} Benchmark results (Table~\ref{tab:mainntv2}, GUE and Genomic Benchmarks) use the final pretrained checkpoint, the full training sets, \texttt{fp32}, AdamW (weight decay $0.01$), $3\%$ warmup then linear decay, $10$ epochs, mean pooling and a linear head, over a $5\times3$ learning-rate $\times$ seed grid ($\{1,3,5\}{\times}10^{-5}\cup\{1,2\}{\times}10^{-4}$). The learning rate is selected on validation data and test performance is averaged over the three seeds; $\pm$ in Table~\ref{tab:mainntv2} is the standard deviation over those seeds.

\paragraph{Controlled protocol.} The controlled data-efficiency comparison (Figure~\ref{fig:benefit}, Tables~\ref{tab:controlled} and~\ref{tab:category}) uses $20$-epoch fine-tunes at learning rate $5\times10^{-5}$ with two seeds, on a fixed pool of $3{,}000$ training and at most $1{,}000$ test sequences per task, with both arms at the $4$\,kb-stage checkpoints used for this comparison. The causal analyses---layer removal, the re-initialised-table control and representation drift---use the same fine-tuning recipe with one seed on four probe tasks (two Nucleotide Transformer and two GUE tasks: splice acceptor, promoter TATA, GUE splice and GUE promoter TATA); their $\pm$ values are standard errors over those tasks. Layer removal and the re-initialised-table control start from the same $4$\,kb-stage checkpoints as the controlled comparison; representation drift starts from $1$\,kb-stage checkpoints.

Table~\ref{tab:controlled} gives the absolute levels behind Figure~\ref{fig:benefit}a.

\begin{table}[tb]
\centering\footnotesize
\setlength{\tabcolsep}{2.5pt}
\begin{tabular}{rrrrl}
\toprule
data & $n_{\text{tr}}$ & NucEngram & no-mem. & $\Delta$ (95\% CI) \\
\midrule
$5\%$   & $150$  & $0.448$ & $0.390$ & $+0.058$ {\tiny\,$[+0.021,+0.094]$} \\
$10\%$  & $300$  & $0.447$ & $0.414$ & $+0.033$ {\tiny\,$[+0.009,+0.058]$} \\
$25\%$  & $750$  & $0.497$ & $0.451$ & $+0.046$ {\tiny\,$[+0.017,+0.075]$} \\
$50\%$  & $1{,}500$ & $0.528$ & $0.479$ & $+0.049$ {\tiny\,$[+0.027,+0.071]$} \\
$100\%$ & $3{,}000$ & $0.556$ & $0.508$ & $+0.048$ {\tiny\,$[+0.031,+0.066]$} \\
\midrule
\multicolumn{2}{l}{\scriptsize $1{,}500$ vs.\ $3{,}000$} & $0.528$ & $0.508$ & $+0.021$ {\tiny\,$[+0.001,+0.041]$} \\
\bottomrule
\end{tabular}
\caption{Mean test MCC over the $18$ Nucleotide Transformer tasks under the controlled protocol (Appendix~\ref{app:protocols}), NucEngram against the no-memory backbone; $n_{\text{tr}}$ is the number of training sequences per task. The upper rows compare the two at equal budgets; every row is significant under a Wilcoxon signed-rank test ($p\le0.008$). The last row is a cross-budget contrast: NucEngram at $1{,}500$ sequences against the no-memory backbone at $3{,}000$, higher on $14$ of $18$ tasks (Wilcoxon $p=0.024$). Each task's score is the mean over two fine-tuning seeds; differences and intervals are computed from these scores before rounding, as the mean and paired-$t$ $95\%$ confidence interval of the $18$ per-task differences. All tests are two-sided. Per-task values are in the released run records (Appendix~\ref{app:code}).}
\label{tab:controlled}
\end{table}

\section{Re-Initialised-Table Control}
\label{app:reinit}
Before fine-tuning, only the two row-embedding tables are redrawn; the pretrained backbone, gate,
projections and convolution are kept bit-identical. The prior-scale arm draws the tables from the
module's initialisation prior, $\mathcal{N}(0,0.02^2)$; the trained-scale arm multiplies the same
draw, per injection layer, by the ratio of the trained table's standard deviation ($0.333$ in both
layers) to the draw's. All weights are then fine-tuned under the controlled protocol, and layer $0$
is removed at test time by replacing its output with its input, with the memory injection kept.
Table~\ref{tab:reinit} gives the results. At the trained scale the redrawn tables score below the
trained ones on every task, by $0.306$, $0.177$, $0.211$ and $0.065$ MCC on NT splice acceptors, NT
promoter (TATA), GUE splice and GUE promoter (TATA).

\begin{table}[tb]
\centering\footnotesize
\setlength{\tabcolsep}{3pt}
\begin{tabular}{lccc}
\toprule
model & full & no layer $0$ & mean $|\Delta|$ \\
\midrule
no memory & $0.731$ & $0.400$ & $0.331${\tiny$\pm$0.066} \\
tables redrawn, prior scale & $0.683$ & $0.685$ & $0.028${\tiny$\pm$0.009} \\
tables redrawn, trained scale & $0.581$ & $0.582$ & $0.006${\tiny$\pm$0.002} \\
trained tables & $0.771$ & $0.768$ & $0.004${\tiny$\pm$0.002} \\
\bottomrule
\end{tabular}
\caption{Re-initialised-table control at \textsc{base}: mean test MCC over the four probe tasks with the full model and with backbone layer $0$ replaced by the identity, and the mean absolute change. One fine-tuning seed; $\pm$ is the standard error over tasks.}
\label{tab:reinit}
\end{table}

\section{Hash Tables and Masking}
\label{app:hash}
Hashing lets one set of tables cover the full $9$-id vocabulary, including \texttt{N}, padding and
the mask id, whose $9^{8}\approx43$M order-$8$ windows would be impractical to index directly. On
clean DNA it behaves almost like direct indexing (Table~\ref{tab:hash}).

\begin{table*}[t]
\centering\footnotesize
\setlength{\tabcolsep}{5pt}
\begin{tabular}{rrrrrrrr}
\toprule
 & ACGT & all-id & table & & ACGT $n$-grams & collide in & windows touched by \\
order $o$ & $n$-grams & windows $9^{o}$ & size $p_{o{,}k}$ & $p_{o{,}k}/4^{o}$ & displaced (\%) & all $4$ heads & MLM corruption (\%) \\
\midrule
3 & 64 & 729 & 1{,}009--1{,}021 & 15.8 & 1.6--6.2 & 0 & 22.2 \\
4 & 256 & 6{,}561 & 4{,}099--4{,}129 & 16.0 & 2.7--4.3 & 0 & 26.0 \\
5 & 1{,}024 & 59{,}049 & 16{,}411--16{,}427 & 16.0 & 2.4--3.2 & 0 & 29.6 \\
6 & 4{,}096 & 531{,}441 & 65{,}537--65{,}551 & 16.0 & 2.7--3.4 & 0 & 33.1 \\
8 & 65{,}536 & 43{,}046{,}721 & 262{,}147--262{,}187 & 4.0 & 11.3--11.7 & 0 & 39.5 \\
\bottomrule
\end{tabular}
\caption{Hash tables of the trained \textsc{base} memory, computed with the model's own hasher over every ACGT $n$-gram, for both injection layers ($K=4$ heads per order in each). \emph{Displaced} is the fraction of ACGT $n$-grams that do not obtain a slot of their own in a given head, $(N-\text{distinct slots})/N$; the range is over heads and layers. No ACGT $n$-gram shares its slot with another $n$-gram in all four heads, so every ACGT $n$-gram retrieves a distinct concatenated vector. ACGT $n$-grams reach 18.1\% of the table rows; the remaining rows are addressed only by windows containing \texttt{N}, padding or the mask id. The last column is the fraction of $o$-gram windows that contain at least one corrupted token under the pretraining span masking ($1$--$6$\,nt spans, $15\%$ of positions, $80/10/10$), measured with the training code on $2{,}000$ GRCh38 windows of $1024$\,nt.}
\label{tab:hash}
\end{table*}

\section{Frozen-Representation Evaluation}
\label{app:frozen}
\begin{figure*}[t]
\centering
\includegraphics[width=\textwidth]{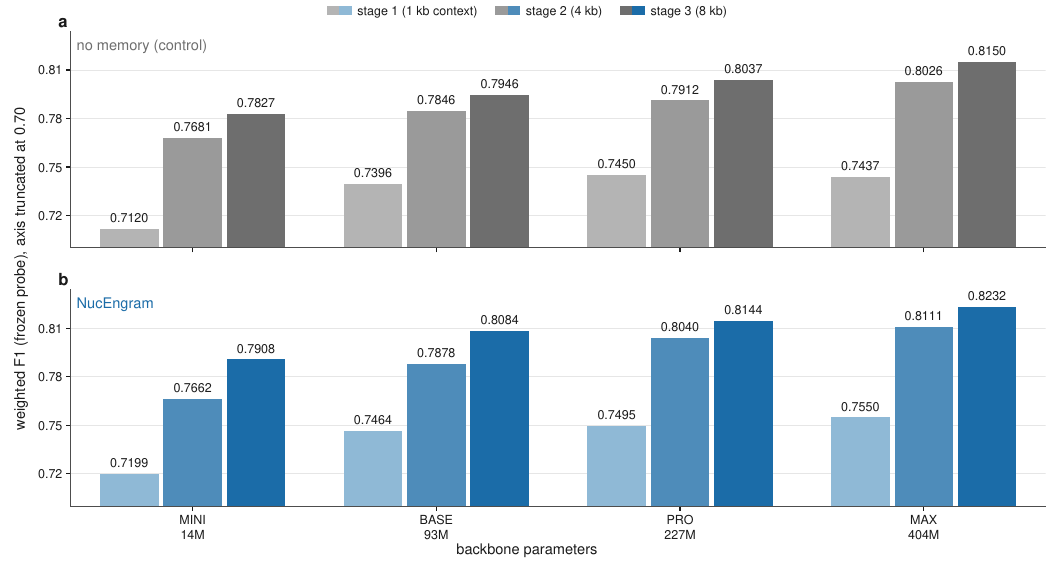}
\caption{Frozen GENCODE v41 biotype probes \citep{frankish2021gencode} across backbone sizes and
curriculum stages. Mean-pooled pretrained representations are evaluated with a fixed
gradient-boosted-tree classifier. Eleven of twelve matched cells favour NucEngram, with a median
gain of $+0.008$ weighted $F_1$.}
\label{fig:embedscale}
\end{figure*}

Figure~\ref{fig:embedscale} shows every backbone size crossed with
every curriculum stage, memory arm against its paired no-memory control.

\section{Measured Cost and Compute}
\label{app:cost}
Table~\ref{tab:throughput} gives measured throughput and memory at \textsc{base}; in \texttt{bf16} the
tables occupy $0.27$\,GB.

\begin{table*}[t]
\centering\small
\setlength{\tabcolsep}{6pt}
\begin{tabular}{llrrrrr}
\toprule
 & & \multicolumn{3}{c}{tokens/s} & \multicolumn{2}{c}{peak memory (GiB)} \\
\cmidrule(lr){3-5}\cmidrule(lr){6-7}
length $\times$ batch & mode & no memory & NucEngram & change & no memory & NucEngram \\
\midrule
1024 $\times$ 64 & training & 134.0k & 125.9k & $-6.0\%$ & 42.3 & 45.7 \\
 & inference & 398k & 378k & $-5.2\%$ & 2.17 & 2.68 \\
4096 $\times$ 16 & training & 81.3k & 77.7k & $-4.4\%$ & 47.5 & 50.9 \\
 & inference & 258k & 246k & $-4.4\%$ & 2.36 & 2.87 \\
\bottomrule
\end{tabular}
\caption{Measured cost of the memory at \textsc{base}: one NVIDIA RTX PRO $6000$ Blackwell, PyTorch SDPA attention, \texttt{bf16} autocast with \texttt{fp32} weights, AdamW with the pretraining parameter groups; training is a full forward, backward and optimiser step. Median of $30$ timed steps after $10$ warm-up steps.}
\label{tab:throughput}
\end{table*}

\paragraph{Compute infrastructure and software.} Pretraining used NVIDIA H200 GPUs with PyTorch and
DeepSpeed. Fine-tuning, analysis and the cost measurements used NVIDIA RTX PRO $6000$ Blackwell GPUs.
Software versions and complete configurations are provided in the released training files.

\section{Additional Tables}
\label{app:category}\label{app:ledger}\label{app:benchmarks}
Table~\ref{tab:category} breaks the controlled comparison of Figure~\ref{fig:benefit} down by biological
category, Table~\ref{tab:ledger} gives the parameter and per-token arithmetic ledger behind
Figure~\ref{fig:arch}b, and Tables~\ref{tab:gue} and~\ref{tab:gb} compare NucEngram with NucEL and
published models on GUE and Genomic Benchmarks.
\begin{table}[tb]
\centering\footnotesize
\setlength{\tabcolsep}{3.0pt}
\begin{tabular}{lrrrrr}
\toprule
category & $n$ & Nuc- & no & $\Delta$ & $\Delta$ @5\% \\
 &  & Engram & memory &  & data \\
\midrule
Splice site & 3 & 0.688 & 0.604 & $+0.084$ & $+0.142${\tiny$\pm$0.052} \\
Promoter & 3 & 0.767 & 0.729 & $+0.038$ & $+0.083${\tiny$\pm$0.066} \\
Histone mark & 10 & 0.479 & 0.431 & $+0.048$ & $+0.033${\tiny$\pm$0.013} \\
Enhancer & 2 & 0.427 & 0.412 & $+0.015$ & $+0.018${\tiny$\pm$0.035} \\
\bottomrule
\end{tabular}
\caption{The memory's contribution by biological category on the Nucleotide Transformer benchmark (\textsc{base}). ``NucEngram'' and ``no memory'' are test MCC at $100\%$ training data under the controlled protocol of Appendix~\ref{app:protocols}; $\Delta$@5\% is the gap in the low-data regime with its paired standard error.}
\label{tab:category}
\end{table}

\begin{table*}[t]
\centering\footnotesize
\setlength{\tabcolsep}{5pt}
\begin{tabular}{llrrrrrrr}
\toprule
 &  & \multicolumn{4}{c}{parameters (M)} & \multicolumn{3}{c}{FLOPs/token (M)} \\
\cmidrule(lr){3-6}\cmidrule(lr){7-9}
size & dims & bb. & tables & proj. & mem.\ total & bb. & mem. & \% \\
\midrule
\textsc{mini} & 384$\times$8 & 14 & 134.11 & 1.48 & 135.59 & 28 & 2.96 & 10.4 \\
\textsc{base} & 512$\times$22 & 93 & 134.11 & 1.97 & 136.09 & 185 & 3.94 & 2.1 \\
\textsc{pro} & 768$\times$24 & 227 & 134.11 & 2.96 & 137.07 & 453 & 5.91 & 1.3 \\
\textsc{max} & 1024$\times$24 & 404 & 134.11 & 3.94 & 138.06 & 805 & 7.88 & 1.0 \\
\bottomrule
\end{tabular}
\caption{Capacity versus arithmetic, measured from the constructed modules at all four pretrained sizes. The lookup tables are sized by the $n$-gram universe and not by backbone width, so they contribute \emph{exactly} the same $134.11$M parameters at every size ($1{,}397{,}012$ rows of width $48$ per injection layer, $2$ injection layers). The only width-dependent memory parameters are the projections $W_k$, $W_v$, their normalisations and the depthwise convolution, together $1.5$--$3.9$M. The memory's per-token arithmetic relative to the backbone falls from $10.4\%$ to $1.0\%$ as the backbone grows. FLOPs count the backbone's attention projections and feed-forward blocks against the memory's two projections and convolution.}
\label{tab:ledger}
\end{table*}

\begin{table*}[t]
\centering\footnotesize
\setlength{\tabcolsep}{4pt}
\begin{tabular}{lccccccc c}
\toprule
 & \multicolumn{4}{c}{Human tasks} & \multicolumn{3}{c}{Other species} & \\
\cmidrule(lr){2-5}\cmidrule(lr){6-8}
Model & TF-H & PD & CPD & SSP & TF-M & EMP & CVC & Avg. \\
\midrule
DNABERT (3-mer) & 64.43 & 84.63 & 72.96 & 84.14 & 57.73 & 49.54 & 62.23 & 67.95 \\
DNABERT (4-mer) & 64.41 & 82.99 & 71.10 & 84.05 & 59.58 & 48.59 & 59.87 & 67.23 \\
DNABERT (5-mer) & 50.46 & 84.04 & 72.03 & 84.02 & 54.85 & 48.62 & 63.64 & 65.38 \\
DNABERT (6-mer) & 64.17 & 81.70 & 71.81 & 84.07 & 56.43 & 49.10 & 55.50 & 66.11 \\
NT-500M-human & 50.82 & 85.51 & 66.54 & 79.71 & 45.24 & 45.35 & 57.13 & 61.47 \\
NT-500M-1000g & 58.92 & 86.58 & 69.13 & 80.97 & 49.31 & 47.68 & 52.06 & 63.52 \\
NT-2500M-1000g & 61.99 & 86.61 & 68.17 & 85.78 & 56.82 & 50.86 & 66.73 & 68.14 \\
NT-2500M-multi & 63.32 & \textbf{88.14} & 71.62 & 89.36 & 67.01 & 58.06 & \textbf{73.04} & 72.94 \\
DNABERT-2 (117M) & \textbf{70.10} & 84.21 & 70.52 & 84.99 & 67.99 & 55.98 & 71.02 & 72.11 \\
NucEL (93M) & 67.64 & 87.10 & \textbf{75.13} & 90.30 & \textbf{70.62} & 65.01 & 70.29 & 75.16 \\
\midrule
\textbf{NucEngram (93M)} & 68.53 & 84.64 & 74.97 & \textbf{91.12} & 70.34 & \textbf{66.46} & 72.25 & \textbf{75.47} \\
\bottomrule
\end{tabular}
\caption{Comparison on GUE. Scores are MCC$\times100$, macro-F1 for CVC; Avg.\ is the mean of the seven category means. Baselines are transcribed from the published comparison and NucEL from \citet{ding2026nucel} (three seeds, checkpoint with the lowest validation loss); NucEngram selects the learning rate on validation and averages three seeds.}
\label{tab:gue}
\end{table*}

\begin{table*}[t]
\centering\scriptsize
\setlength{\tabcolsep}{3pt}
\begin{tabular}{lccccccc c}
\toprule
Model & \begin{tabular}[b]{@{}c@{}}Coding vs.\\intergenic\end{tabular} & \begin{tabular}[b]{@{}c@{}}Human vs.\\worm\end{tabular} & \begin{tabular}[b]{@{}c@{}}Human enh.\\Cohn\end{tabular} & \begin{tabular}[b]{@{}c@{}}Human enh.\\Ensembl\end{tabular} & \begin{tabular}[b]{@{}c@{}}Human\\regulatory\end{tabular} & \begin{tabular}[b]{@{}c@{}}Human OCR\\Ensembl\end{tabular} & \begin{tabular}[b]{@{}c@{}}Human non-TATA\\promoters\end{tabular} & Avg. \\
\midrule
HyenaDNA & 0.904 & 0.964 & 0.729 & 0.849 & 0.869 & 0.783 & 0.944 & 0.863 \\
Caduceus-Ph & 0.915 & 0.973 & 0.747 & 0.893 & 0.872 & \textbf{0.828} & 0.946 & 0.882 \\
Caduceus-PS & 0.910 & 0.968 & 0.745 & 0.900 & 0.873 & 0.818 & 0.945 & 0.880 \\
NT-v2 100M & 0.950 & 0.972 & 0.736 & 0.935 & 0.941 & 0.776 & 0.920 & 0.890 \\
NucEL (93M) & 0.941 & 0.975 & 0.735 & \textbf{0.940} & 0.932 & 0.794 & \textbf{0.973} & 0.899 \\
\midrule
\textbf{NucEngram (93M)} & \textbf{0.959} & \textbf{0.976} & \textbf{0.762} & 0.924 & \textbf{0.943} & 0.812 & 0.967 & \textbf{0.906} \\
\bottomrule
\end{tabular}
\caption{Comparison on Genomic Benchmarks. Accuracy; Avg.\ is the mean over the seven tasks shown. Baselines are transcribed from the published comparison and NucEL from \citet{ding2026nucel} (five seeds, checkpoint with the lowest validation loss); NucEngram selects the learning rate on validation and averages three seeds.}
\label{tab:gb}
\end{table*}

\section{Additional Analyses}
\label{app:additional}
\begin{figure*}[t]
\centering
\includegraphics[width=\textwidth]{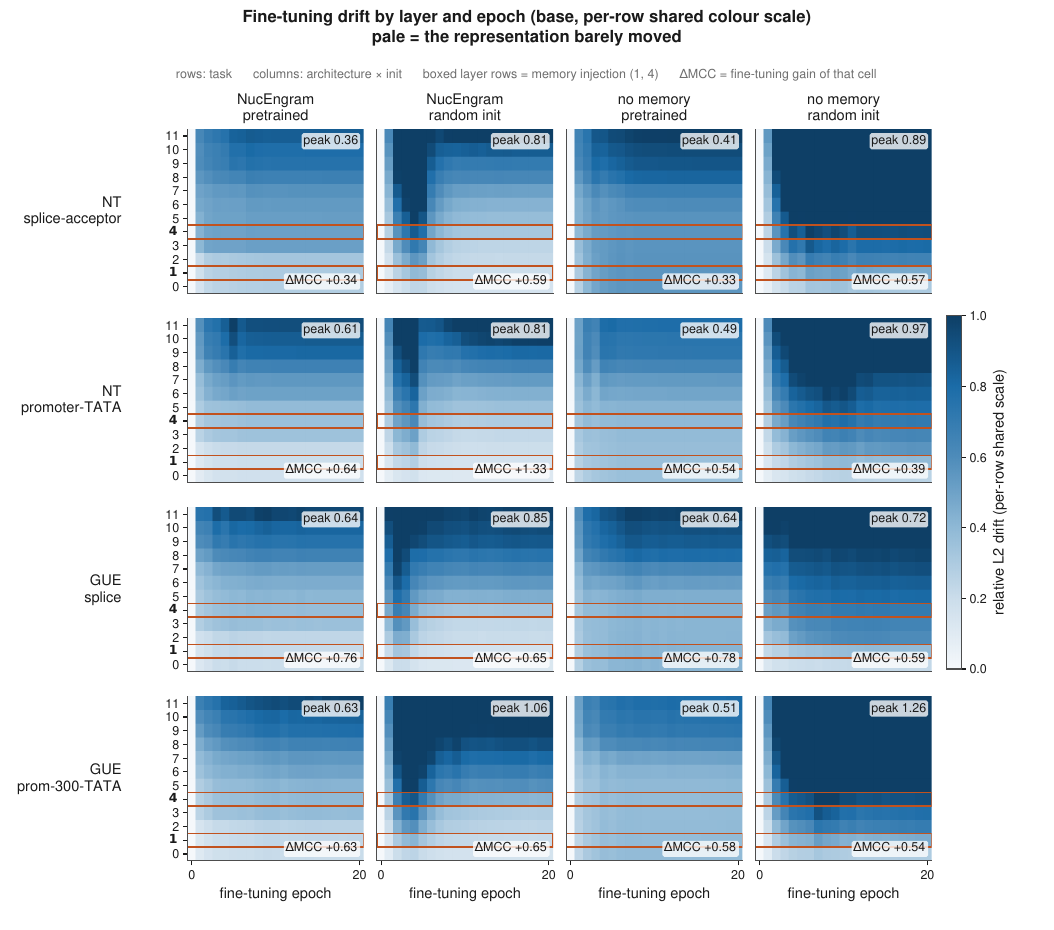}
\caption{Fine-tuning drift per task, the cells averaged in Figure~\ref{fig:mechanism}c. Rows are the
four probe tasks; columns are NucEngram and the no-memory backbone, each from its pretrained
checkpoint and from random initialisation. Colour is the relative $L_2$ change of each layer's
representation of a fixed batch of test sequences since the start of fine-tuning, by epoch, on a
per-row scale; boxed rows are the injection layers.}
\label{fig:drift}
\end{figure*}

The analyses in this appendix use the final \textsc{base} checkpoint, the one evaluated on the
benchmarks, except representation drift (Figure~\ref{fig:drift}), which starts from $1$\,kb-stage
checkpoints. Where the memory is switched off, its residual addition is set to zero at both injection
layers unless a single layer is named.

\begin{figure*}[t]
\centering
\includegraphics[width=\textwidth]{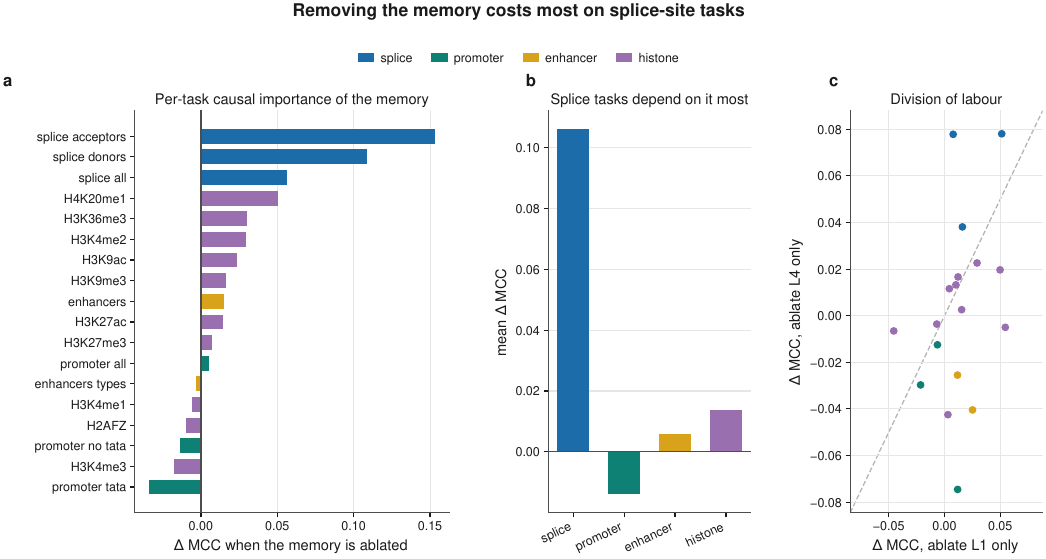}
\caption{Memory knockout by task. A logistic-regression probe is trained on frozen, mean-pooled
final-layer embeddings (up to $2{,}000$ training and $1{,}000$ test sequences per task), once with
the memory on and once with it switched off. \textbf{(a)} MCC with the memory minus MCC without
it, for each Nucleotide Transformer task. \textbf{(b)} Mean of (a) by task category.
\textbf{(c)} The same difference with only layer $4$ ($y$) or only layer $1$ ($x$) switched off,
one point per task.}
\label{fig:task_ablation}
\end{figure*}

\begin{figure*}[t]
\centering
\includegraphics[width=\textwidth]{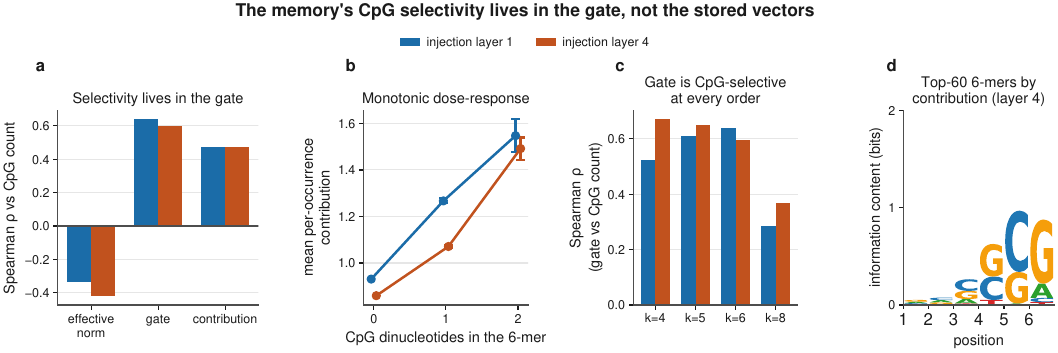}
\caption{Gate selectivity for CpG-rich $n$-grams, measured over $4{,}000$ held-out chr22 windows of
$1{,}024$\,bp. \textbf{(a)} Spearman correlation with the number of CpG dinucleotides in the
$6$-mer, for the effective norm of the stored row, the mean gate, and their product, the
per-occurrence contribution. \textbf{(b)} Mean per-occurrence contribution against the number of
CpG dinucleotides. \textbf{(c)} Gate--CpG correlation at each $n$-gram order. \textbf{(d)} Sequence
logo of the $60$ $6$-mers with the largest contribution at layer $4$.}
\label{fig:gate_cpg}
\end{figure*}

\begin{figure*}[t]
\centering
\includegraphics[width=\textwidth]{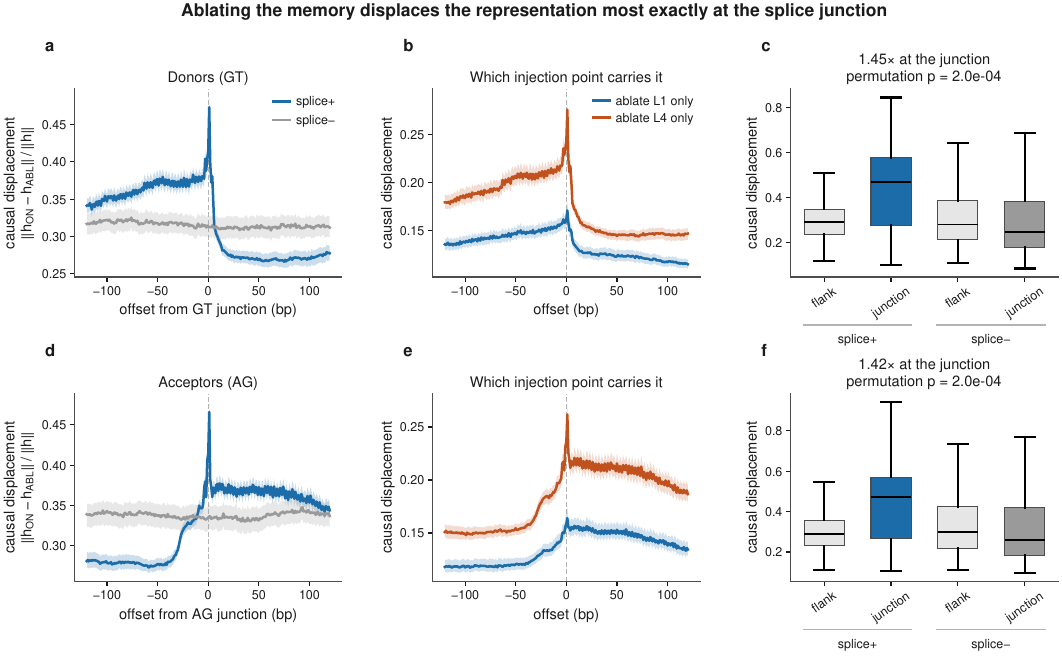}
\caption{Effect of switching the memory off on the final hidden state around splice junctions
(Nucleotide Transformer splice-site tasks, $600$\,bp windows). Displacement at position $t$ is
$\lVert h_{\mathrm{on}}(t)-h_{\mathrm{off}}(t)\rVert$ divided by the sequence mean of
$\lVert h_{\mathrm{on}}\rVert$. Positives ($780$ donors, $822$ acceptors) are aligned on the
canonical \texttt{GT} or \texttt{AG}; as many negatives are aligned at the same offset.
\textbf{(a, d)} Displacement by offset from the donor and acceptor junction, positives and
negatives; bands are $95\%$ bootstrap intervals. \textbf{(b, e)} Positives with only layer $1$ or
only layer $4$ switched off. \textbf{(c, f)} Per-sequence displacement at the junction and over
positions more than $40$\,bp away; $p$ from a permutation test.}
\label{fig:splice_ablation}
\end{figure*}

\end{document}